\documentclass[11pt]{amsart}
\usepackage[T1]{fontenc}
\usepackage[utf8]{inputenc}
\usepackage{lmodern,microtype}
\usepackage[margin=28mm]{geometry}
\usepackage{amsmath,amssymb,amsthm,mathtools,booktabs,graphicx,array}
\usepackage{tikz}
\usetikzlibrary{arrows.meta,positioning,shapes.geometric}
\usepackage[colorlinks=true,linkcolor=blue!50!black,citecolor=blue!50!black,urlcolor=blue!50!black]{hyperref}
\usepackage{xcolor}
\usepackage{cite}
\usepackage{url}
\numberwithin{equation}{section}

\newtheorem{theorem}{Theorem}[section]
\newtheorem{lemma}[theorem]{Lemma}
\newtheorem{proposition}[theorem]{Proposition}
\newtheorem{corollary}[theorem]{Corollary}
\newtheorem{conjecture}[theorem]{Conjecture}
\theoremstyle{definition}
\theoremstyle{remark}\newtheorem{remark}[theorem]{Remark}

\newcommand{\R}{\mathbb R}\newcommand{\Z}{\mathbb Z}\newcommand{\C}{\mathbb C}\newcommand{\Q}{\mathbb Q}

\newcommand{\FP}{\operatorname{FP}}
\newcommand{\GL}{\mathrm{GL}}
\newcommand{\norm}[1]{\lVert#1\rVert}
\DeclareMathOperator{\diag}{diag}\DeclareMathOperator{\tr}{tr}

\newcommand{\cB}{\mathcal B}\newcommand{\cP}{\mathcal P}

\begin{document}

\title[BCC and FCC as Epstein zeta minimizers]{Body-centred cubic and face-centred cubic lattices as minimizers of the three-dimensional Epstein zeta function}

\author{Zhongpu Qiu}
\address{[Shanghai AI Laboratory, Shanghai 200433, China; slszqzp@outlook.com]}
\author{Xinyu Cheng}
\address{[Research Institute of Intelligent Complex Systems, Fudan University, Shanghai 200433, China]}
\author{Hongxia Hao}
\address{[Shanghai AI Laboratory, Shanghai 200433, China; haohongxia@pjlab.org.cn]}
\author{Jiazhen Liu}
\address{[Research Institute of Intelligent Complex Systems, Fudan University, Shanghai 200433, China; liujiazhen@fudan.edu.cn]}
\date{\today}

\begin{abstract}
Which crystal structure minimizes the energy of identical repelling particles is a classical question in mathematical physics. For lattices interacting through an inverse power law $|x|^{-2s}$ the energy is the Epstein zeta function. Sarnak and Str\"ombergsson conjectured in 2006 that, among three-dimensional lattices of fixed density, it is minimized by the body-centred cubic (BCC) lattice for $0<s<3/4$ and by the face-centred cubic (FCC) lattice for $s>3/4$, the two lattices exchanging roles at the point fixed by the functional equation. The range $s>3/2$, where the lattice sum converges, has recently been announced by Luo and Wei. In this paper we prove the conjecture in the complementary range $0<s<3/2$, in which the energy must be renormalized and which contains the Coulomb case. We show that BCC is the unique minimizer for $s<3/4$, that FCC is the unique minimizer for $s>3/4$, and that exactly these two lattices minimize at $s=3/4$. Together with the result of Luo and Wei, this completes the Epstein part of the conjecture. The proof is computer-assisted: duality reduces the problem to one half of the interval, and the remaining inequality is certified by local stability estimates near the two cubic lattices, combined with a rigorous interval subdivision of the space of lattices and exponents.
\end{abstract}

\maketitle
\setcounter{tocdepth}{1}
\tableofcontents

\section{Introduction}\label{sec:intro}

\subsection{Crystallization and lattice energies}\label{sec:intro1}
A basic question in the theory of crystallization is which periodic arrangement a system of identical particles selects at zero temperature. Proving that ground states are periodic at all is notoriously difficult. In two dimensions it has been achieved only for special interactions~\cite{Theil2006}, and in three dimensions it remains open for every physically realistic potential; see~\cite{BlancLewin2015} for a review and~\cite{Lewin2022} for Coulomb and Riesz gases. A natural and far more tractable first step is to fix the density and ask which \emph{lattice} has the lowest energy. Even this restricted question is subtle. The space of unit-covolume lattices in $\R^3$ modulo rotations is a non-compact five-dimensional space, and the energies of the natural candidates are extremely close.

The question has a long history in physics. In 1934 Wigner argued that a dilute electron gas in a uniform neutralizing background should crystallize~\cite{Wigner1934}, and a year later Fuchs compared the electrostatic energies of point charges on the simple cubic, face-centred cubic (FCC) and body-centred cubic (BCC) lattices and found BCC to be the lowest~\cite{Fuchs1935}. The BCC--FCC comparison has since recurred in the physics of one-component plasmas, the crusts of white dwarfs and neutron stars, dusty plasmas and trapped ions. A widely shared intuition is that long-range interactions favour BCC, which distributes charge slightly more uniformly on large scales, whereas short-range interactions favour the close-packed FCC lattice. For the Coulomb interaction the two energies differ only in the fifth significant digit (Table~\ref{tab:values}).

For an inverse power interaction $|x|^{-p}$ the energy per particle of a lattice $L$ is, up to the pair-counting factor $1/2$, the Epstein zeta function
\begin{equation}\label{eq:E}
E_L(s)=\sum_{v\in L\setminus\{0\}}|v|^{-2s},\qquad p=2s .
\end{equation}
The series converges for $\Re s>3/2$, that is, for interactions that decay faster than $|x|^{-3}$. It continues meromorphically to $\C$ with a single simple pole at $s=3/2$, whose residue $2\pi$ is the same for all $L$, and $E_L(0)=-1$ for every $L$. For $0<s<3/2$ the continued value is the renormalized energy of the lattice in a uniform neutralizing background~\cite{Lewin2022,BlancLewin2015,BST2023}; the Coulomb case is $s=1/2$. We use the convention \eqref{eq:E} throughout, without a factor $1/2$.

\subsection{Duality and the Sarnak--Str\"ombergsson conjecture}
In dimension two the problem was solved long ago. Rankin, Cassels, Ennola and Diananda showed that the triangular lattice minimizes the Epstein zeta function for every $s>0$~\cite{Rankin1953,Cassels1959}, and Montgomery showed that it also minimizes the theta function $\Theta_L(\alpha)=\sum_{v\in L}e^{-\pi\alpha|v|^2}$ for every $\alpha>0$~\cite{Montgomery1988}. In dimensions eight and twenty-four, the $E_8$ and Leech lattices minimize every completely monotone energy among all periodic configurations~\cite{CKMRV2022}, as conjectured by Cohn and Kumar~\cite{CohnKumar2007}.

Dimension three is different, and the reason is duality. Poisson summation relates sums over $L$ to sums over its dual lattice $L^*$ and gives the functional equation
\[
\pi^{-s}\Gamma(s)\,E_L(s)=\pi^{-(3/2-s)}\Gamma(\tfrac32-s)\,E_{L^*}(\tfrac32-s).
\]
For very short-range interactions ($s$ large) only nearest neighbours matter, and the densest lattice, FCC, is the natural winner. Its dual is BCC. The functional equation turns ``FCC wins at $s$'' into ``BCC wins at $\frac32-s$'', so BCC is the natural candidate for long-range interactions. The two predictions meet at the self-dual exponent $s=3/4$, where FCC and BCC have exactly the same energy. Ennola~\cite{Ennola1964} showed that both lattices are local minimizers for every $s>0$. Sarnak and Str\"ombergsson~\cite{SarnakStrombergsson2006} proved that FCC uniquely minimizes the height of three-dimensional flat tori, proved local results in dimensions four, eight and twenty-four, and formulated the global picture as a conjecture~\cite[Sect.~5]{SarnakStrombergsson2006}.

\begin{conjecture}[Sarnak--Str\"ombergsson]\label{conj:SS}
Among lattices of covolume one in $\R^3$, the Epstein zeta function $E_L(s)$ is uniquely minimized, up to isometry, by FCC for $s>3/4$ and by BCC for $0<s<3/4$; at $s=3/4$ both are minimizers. The theta function $\Theta_L(\alpha)$ is uniquely minimized by FCC for $\alpha>1$ and by BCC for $\alpha<1$.
\end{conjecture}

The conjecture thus asserts that the two cubic branches cross exactly once, at the self-dual point, and that no third lattice ever does better. Three preprints from the autumn of 2026 bear on it; Table~\ref{tab:status} summarizes the current status. Luo and Wei~\cite{LuoWei2026} announce the theta part and the Epstein part for the convergent range $s>3/2$, and state explicitly that the range $s<3/2$ is not covered. Muratov and Novaga~\cite{MuratovNovaga2026} announce a computer-assisted proof of the Coulomb case $s=1/2$. Luo and Wei also treat dimension four~\cite{LuoWei4D2026} and screened Coulomb energies in dimension three~\cite{LuoWeiYukawa2026}. Further local results for these and other lattices, for more general interaction energies, and numerical studies of three-dimensional Riesz lattice energies can be found in~\cite{Coulangeon2006,Betermin2019,BST2023,CooperSchwerdtfeger2025}; a computer-assisted proof of optimality for a related family of two-dimensional lattice energies is given in~\cite{Betermin2023}.

\begin{table}[t]
\centering\small
\caption{Status of the lattice minimization problem for the Epstein zeta function in low dimensions, as of November 2026. ``Preprint'' marks results announced on arXiv and not yet refereed.}\label{tab:status}
\begin{tabular}{@{}l l l@{}}
\toprule
dimension, range & minimizer & reference\\
\midrule
$d=2$, all $s>0$ & triangular & \cite{Rankin1953,Cassels1959,Montgomery1988}\\
$d=3$, $s>3/2$ & FCC & \cite{LuoWei2026} (preprint)\\
$d=3$, $s=3/2$ (finite part) & FCC & \cite{SarnakStrombergsson2006} (via heights), Theorem~\ref{thm:main}\\
$d=3$, $3/4<s<3/2$ & FCC & \textbf{Theorem~\ref{thm:main}}\\
$d=3$, $s=3/4$ & FCC and BCC & \textbf{Theorem~\ref{thm:main}}\\
$d=3$, $0<s<3/4$ & BCC & \textbf{Theorem~\ref{thm:main}}; $s=1/2$ also \cite{MuratovNovaga2026} (preprint)\\
$d=4$, all $s>0$ & $D_4$ & \cite{LuoWei4D2026} (preprint; $s>2$ stated)\\
$d=8,24$, all $s>0$ & $E_8$, Leech & \cite{CKMRV2022}\\
\bottomrule
\end{tabular}
\end{table}

\subsection{Main result}
Our main result settles the conjecture in the range $0<s<3/2$, in which the lattice sum diverges and must be renormalized. The minimizer is BCC below the self-dual exponent and FCC above it, and at the self-dual exponent the two cubic lattices, and only they, are minimizers.

\begin{theorem}\label{thm:main}
Let $L\subset\R^3$ be any lattice of covolume one, and let $F$ and $B$ be the unit-covolume FCC and BCC lattices \eqref{eq:FB}.
\begin{enumerate}
\item If $0<s<3/4$, then $E_L(s)\ge E_B(s)$, with equality if and only if $L$ is isometric to $B$.
\item If $s=3/4$, then $E_L(s)\ge E_F(s)=E_B(s)$, with equality if and only if $L$ is isometric to $F$ or to $B$.
\item If $3/4<s<3/2$, then $E_L(s)\ge E_F(s)$, with equality if and only if $L$ is isometric to $F$.
\item At $s=3/2$, $\FP E_L\ge\FP E_F$, with equality if and only if $L$ is isometric to $F$, where
\[
\FP E_L=\lim_{s\to3/2}\Bigl(E_L(s)-\frac{2\pi}{s-3/2}\Bigr).
\]
\end{enumerate}
\end{theorem}

\begin{figure}[t]
\centering
\includegraphics[width=0.74\textwidth]{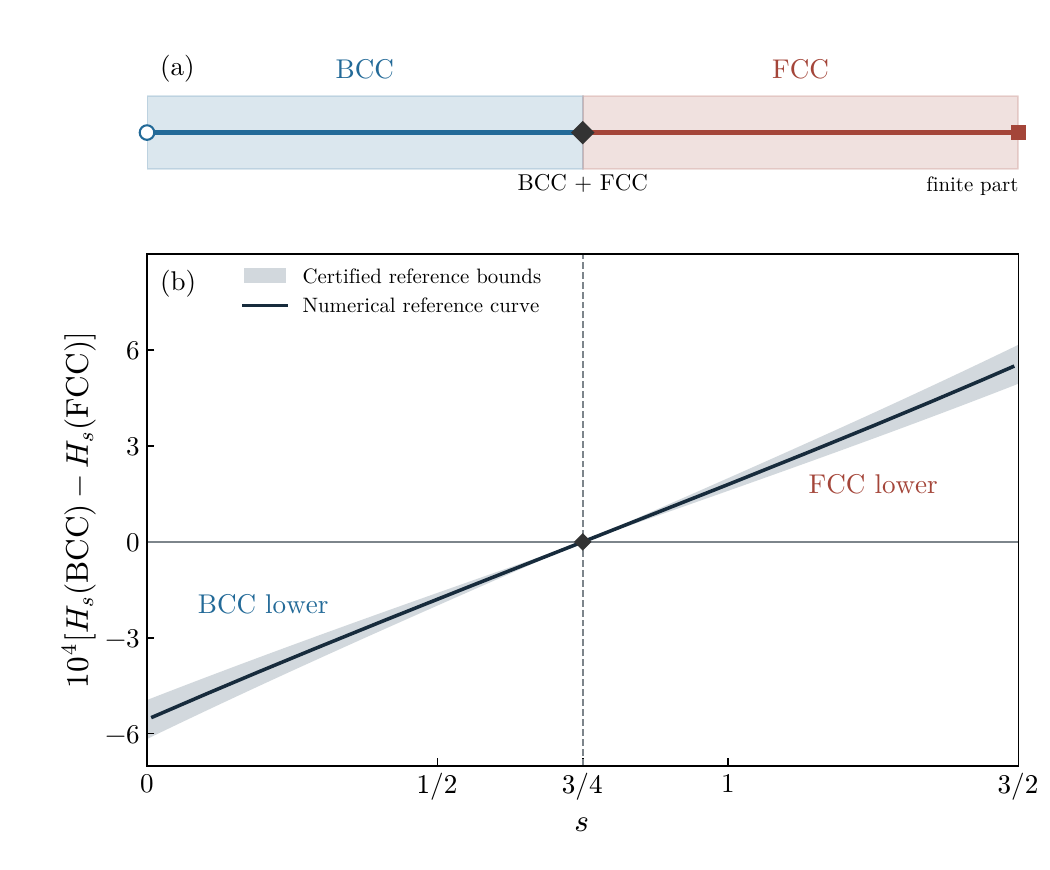}
\caption{(a) Global minimizers among unit-covolume lattices in $\R^3$ for $0<s\le3/2$ (Theorem~\ref{thm:main}). The point $s=0$ is excluded because $E_L(0)=-1$ for every $L$; at $s=3/2$ finite parts are compared. (b) The difference $H_s(B)-H_s(F)$ of the positive Ewald functional \eqref{eq:H} between the two reference lattices. The shaded band is the enclosure obtained by integrating the certified derivative bounds of Proposition~\ref{prop:crossing} from the exact zero at $s=3/4$; the curve is a floating-point evaluation shown for orientation.}\label{fig:phase}
\end{figure}

Figure~\ref{fig:phase} summarizes the statement. Items (1) and (3) are new except at the Coulomb exponent $s=1/2$, where (1) is the result announced in~\cite{MuratovNovaga2026}, and at its dual $s=1$. Item (2) determines the coexistence point and shows that no third lattice appears there. Item (4) is not new: by the functional equation it is equivalent to the statement that BCC uniquely minimizes $E_L'(0)$ (Corollary~\ref{cor:height}), and hence to the theorem of Sarnak and Str\"ombergsson that FCC minimizes the height of flat tori~\cite{SarnakStrombergsson2006}. Our certificate gives an independent proof of that statement.

\begin{corollary}\label{cor:all}
Assume the theorem announced in~\cite{LuoWei2026} for $s>3/2$. Then the Epstein part of Conjecture~\ref{conj:SS} holds: among unit-covolume lattices in $\R^3$, the unique minimizer of $E_L(s)$ is BCC for $0<s<3/4$ and FCC for $s>3/4$ (finite part at $s=3/2$), and at $s=3/4$ the minimizers are exactly BCC and FCC.
\end{corollary}

Beyond the classification of minimizers we obtain three quantitative statements (Section~\ref{sec:consequences}). The two branches cross transversally: $\frac3{5000}<\frac{d}{ds}\bigl(H_s(B)-H_s(F)\bigr)<\frac9{10000}$ on $[0,3/2]$ in the normalization \eqref{eq:H}. Both cubic lattices remain strict local minimizers throughout $0<s<3/2$, including at the crossing, so the change of minimizer is not caused by a loss of stability. Finally, any lattice whose normalized energy is within $10^{-10}$ of the minimum lies in an explicit coordinate neighbourhood of FCC or BCC.

\subsection{Physical interpretation}
In the Riesz language, Theorem~\ref{thm:main} and Corollary~\ref{cor:all} say that among Bravais lattices in a neutralizing background BCC is selected for $0<p<3/2$ and FCC for $p>3/2$. This confirms, within the class of lattices, the intuition recalled in Section~\ref{sec:intro1} that long-range interactions favour BCC and short-range interactions FCC, and it places the change of structure exactly at the self-dual exponent $p=3/2$. Moreover, the change is a crossing between two locally stable structures (Corollary~\ref{cor:envelope}), not an instability of one of them. The result says nothing about configurations with several particles per primitive cell, non-periodic configurations, or positive temperature. In dimensions five and seven the lowest known Gaussian-core energies are, at some densities, attained by non-lattice periodic configurations~\cite{CKS2009}, so the restriction to lattices is essential in general.

\subsection{Difficulties and strategy of the proof}\label{sec:strategy}
A computer-assisted proof of a lattice inequality at a single exponent, such as the Coulomb case treated in~\cite{MuratovNovaga2026}, rests on a simple principle. After a reduction to a compact set of shapes, the minimizer beats every competitor outside a small neighbourhood of itself by a definite margin. A finite subdivision with rigorous bounds can then verify the inequality box by box, while a local convexity estimate takes care of the neighbourhood. Extending this to a continuum of exponents meets three obstacles, each of which destroys the margin somewhere in the parameter range.

\begin{figure}[t]
\centering
\includegraphics[width=0.56\textwidth]{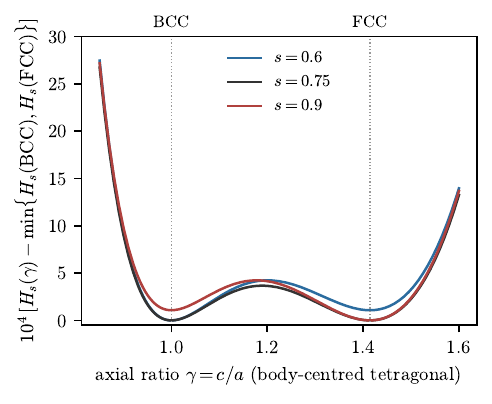}
\caption{Floating-point illustration: $H_s$ along the body-centred tetragonal (Bain) family with axial ratio $\gamma$, which passes through BCC at $\gamma=1$ and FCC at $\gamma=\sqrt2$, relative to the smaller of the two cubic values. For $s<3/4$ the BCC well is lower, for $s>3/4$ the FCC well; at $s=3/4$ the two are exactly equal. Both wells persist across the crossing.}\label{fig:bain}
\end{figure}

The first and most serious obstacle is coexistence. At $s=3/4$ FCC and BCC have exactly the same energy, and near $s=3/4$ their difference is proportional to $|s-\frac34|$. Figure~\ref{fig:bain} shows the two wells along the Bain path, which deforms BCC continuously into FCC: as $s$ crosses $3/4$ the wells exchange order, but neither disappears. A subdivision that compares every box with FCC therefore cannot cover the neighbourhood of BCC uniformly as $s\to\frac34$. The second obstacle lies at the left end of the interval. Since $E_L(0)=-1$ for every lattice, all energy differences tend to zero as $s\to0$. The third lies at the right end, where $E_L(s)$ has a pole and only finite parts can be compared.

We remove the last two obstacles by an exact symmetry and handle the first by splitting the comparison near BCC into two parts. The starting point is the positive functional $H_s$ of \eqref{eq:H}, obtained by an Ewald splitting of the Mellin integral. It is related to the Epstein function by $\pi^{-s}\Gamma(s)E_L(s)=\frac1{s-3/2}-\frac1s+H_s(Y)$, so that for $0<s<3/2$ the two have the same minimizers, and it is exactly self-dual, $H_s(Y)=H_{3/2-s}(Y^{-1})$. Since BCC is the dual of FCC, it suffices to show that FCC minimizes $H_s$ on the closed interval $I=[3/4,3/2]$. The statement for $0<s<3/4$ then follows by duality, without any estimate near $s=0$, and $H_s$ is finite at $s=3/2$.

Near BCC we do not compare with FCC directly. Instead we write
\[
H_s(Y)-H_s(F)=\bigl[H_s(Y)-H_s(B)\bigr]+\bigl[H_s(B)-H_s(F)\bigr]
\]
and bound the two brackets separately. The first is controlled by a quadratic growth estimate around BCC that holds uniformly for $s\in I$ (Proposition~\ref{prop:local}). The second depends on $s$ alone; it vanishes at $s=3/4$ and has a certified positive slope (Proposition~\ref{prop:crossing}). Their sum is positive except at BCC itself, and its zero at $s=3/4$ is exactly the coexistence predicted by the conjecture. The same growth estimate around FCC handles the other well.

\begin{figure}[t]
\centering
\begin{tikzpicture}[
  box/.style={draw,rounded corners=2pt,align=center,font=\small,inner sep=3pt,text width=30mm,minimum height=12mm},
  key/.style={box,fill=blue!6},
  arr/.style={-{Stealth[length=2mm]},semithick}]
\node[key] (ew) at (0,0) {Positive Ewald form $H_s$, duality (Prop.~\ref{prop:ewald})};
\node[box] (cusp)  at (-5.4,-2.1) {Uniform cusp\\ exclusion\\ (Prop.~\ref{prop:cusp})};
\node[box] (cover) at (-1.8,-2.1) {Reduction; 13,151 initial boxes (Sect.~\ref{sec:roots})};
\node[box] (loc)   at ( 1.8,-2.1) {Local growth at FCC and BCC (Prop.~\ref{prop:local})};
\node[box] (cross) at ( 5.4,-2.1) {Reference crossing $D'(s)>\frac3{5000}$ (Prop.~\ref{prop:crossing})};
\node[box] (tree)  at ( 0,-4.3) {Forest of 76,535 certified leaves (Prop.~\ref{prop:forest})};
\node[key] (I)     at ( 0,-6.4) {FCC minimizes $H_s$ on $[\frac34,\frac32]$ (Sect.~\ref{sec:proof})};
\node[key] (thm)   at ( 0,-8.5) {Theorem~\ref{thm:main} on all of $0<s\le\frac32$};
\draw[arr] (ew.south)--(cusp.north);
\draw[arr] (ew.south)--(cover.north);
\draw[arr] (ew.south)--(loc.north);
\draw[arr] (ew.south)--(cross.north);
\draw[arr] (cover.south)--(tree.north west);
\draw[arr] (loc.south)--(tree.north east);
\draw[arr] (cross.south)|-(tree.east);
\draw[arr] (cusp.south)|-(I.west);
\draw[arr] (tree.south)--(I.north);
\draw[arr] (I.south)--node[right,font=\small,xshift=1mm]{duality $s\mapsto\frac32-s$} (thm.north);
\end{tikzpicture}
\caption{Structure of the proof. Shaded boxes are the analytic backbone; the others are computer-assisted inequalities.}\label{fig:roadmap}
\end{figure}
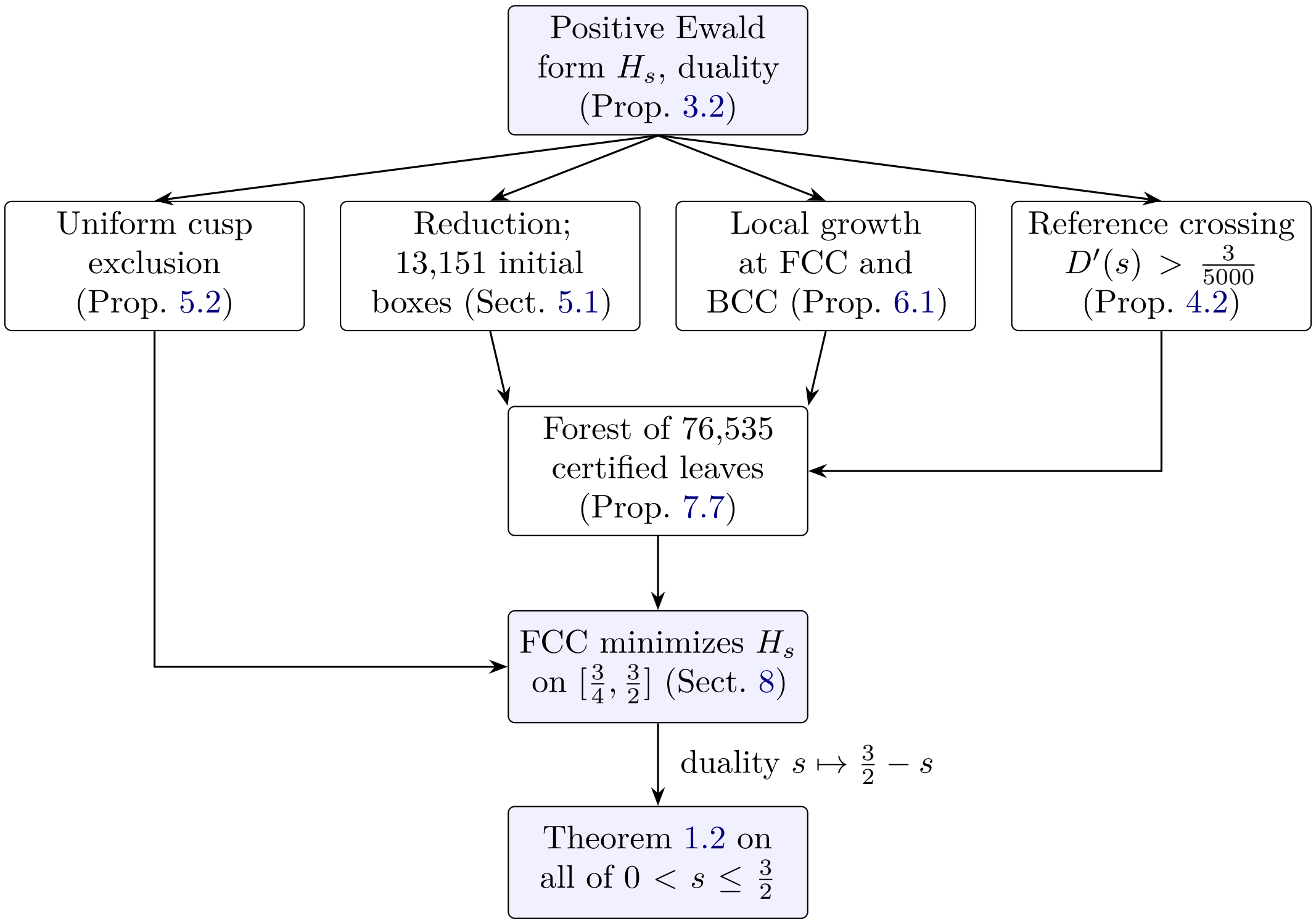

The remaining lattices are treated in two steps. Lattices with a very short vector, which make up the non-compact part of the shape space, are excluded by an elementary bound that is uniform in $s$ (Proposition~\ref{prop:cusp}). The remaining compact set of reduced shapes is covered by 13,151 boxes. Each box, multiplied by the exponent interval $I$, is subdivided adaptively in six variables until one of a small number of rigorous inequalities holds on every piece (Section~\ref{sec:exterior}). Treating $s$ as a sixth interval variable, with Taylor bounds in the shape and chord bounds in $s$, is what makes a continuum of exponents accessible to a finite computation. Figure~\ref{fig:roadmap} shows how the pieces fit together.

\subsection{Relation to concurrent work}
Our first certificate, obtained independently of~\cite{MuratovNovaga2026}, was for the Coulomb point alone; it is described in Section~\ref{sec:coulomb}. The present proof supersedes it. The reduction to a compact domain and the use of a positive Ewald series are common to all computer-assisted approaches to this problem, and to the height computation of~\cite{SarnakStrombergsson2006}. Besides treating the exponent as a variable and reducing to $[3/4,3/2]$ by self-duality, the new technical ingredients are a cusp bound that is uniform in $s$ (a single short vector does not suffice; Remark~\ref{rem:cusp}), a local energy-growth certificate that holds uniformly in $s$ without requiring pointwise Hessian positivity on the whole neighbourhood, and the combination of local growth with the certified crossing slope near the coexistence point.

\subsection{Organization and notation}
Section~\ref{sec:lattices} fixes notation for lattices, Gram matrices and the two cubic lattices. Section~\ref{sec:ewald} derives the positive Ewald representation and the tail bounds used throughout. Section~\ref{sec:ref} studies the two reference branches. Section~\ref{sec:cusp} contains the reduction theory and the cusp exclusion, Section~\ref{sec:local} the local analysis, and Section~\ref{sec:exterior} the certified subdivision. The proof of Theorem~\ref{thm:main} is assembled in Section~\ref{sec:proof}, consequences are collected in Section~\ref{sec:consequences}, and Section~\ref{sec:discussion} discusses scope and extensions. Appendix~\ref{app:repro} describes the software and how to reproduce the computation, Appendix~\ref{app:geometry} analyses the structure of the certificate, and Appendix~\ref{app:elem} contains an elementary tail estimate.

We write $Y[m]=m^{\mathsf T}Ym$ for $m\in\Z^3$, $\norm\cdot_2$ and $\norm\cdot_\infty$ for the Euclidean and maximum norms, $A\succeq B$ for the Loewner order, and $I=[3/4,3/2]$ for the parameter interval of the computation. ``Box'' means a product of closed intervals with rational endpoints. All numerical constants used in the proof are rational numbers or are enclosed by rigorous balls; decimals in the text are rounded for readability.

\section{Lattices, Gram matrices and the two cubic lattices}\label{sec:lattices}

A lattice $L=M\Z^3$ with $M\in\GL_3(\R)$ has Gram matrix $Y=M^{\mathsf T}M$, which is symmetric positive definite with $\det Y=\operatorname{covol}(L)^2$. Two Gram matrices describe isometric lattices if and only if $Y'=U^{\mathsf T}YU$ for some $U\in\GL_3(\Z)$. The dual lattice $L^*=\{w:w\cdot v\in\Z\ \forall v\in L\}=M^{-\mathsf T}\Z^3$ has Gram matrix $Y^{-1}$. We always assume $\det Y=1$.

The unit-covolume FCC and BCC lattices are
\begin{equation}\label{eq:FB}
F=2^{-1/3}\{z\in\Z^3:z_1+z_2+z_3\in2\Z\},\qquad
B=2^{1/3}\bigl(\Z^3\cup(\Z^3+(\tfrac12,\tfrac12,\tfrac12))\bigr).
\end{equation}
Let $t=2^{1/3}$, $c=2^{-2/3}$ and $g=2^{-4/3}$. Convenient Gram matrices are
\begin{equation}\label{eq:YFB}
Y_F=c\begin{pmatrix}2&1&1\\1&2&1\\1&1&2\end{pmatrix},\qquad
Y_B=g\begin{pmatrix}3&1&1\\1&3&-1\\1&-1&3\end{pmatrix}.
\end{equation}
Writing $\mathbf 1=(1,1,1)^{\mathsf T}$ and $v=(-1,1,1)^{\mathsf T}$, one has $Y_F=c(I+\mathbf 1\mathbf 1^{\mathsf T})$ and $Y_B=g(4I-vv^{\mathsf T})$. Hence $Y_F$ has eigenvalues $c,c,4c$ and $Y_B$ has $g,4g,4g$; both have determinant one.

\begin{lemma}\label{lem:dualFB}
With the signed permutation $W=\left(\begin{smallmatrix}0&-1&0\\0&0&-1\\1&0&0\end{smallmatrix}\right)$ one has $Y_B^{-1}=W^{\mathsf T}Y_FW$. Thus $B^*$ is isometric to $F$ and $F^*$ to $B$. The lattices $F$ and $B$ are not isometric: they have $12$ and $8$ shortest nonzero vectors respectively. Both $L\in\{F,B\}$ and $L^*$ are invariant under the group of $48$ signed permutations of the coordinates.
\end{lemma}

\begin{proof}
The first identity is a direct computation with rational matrices, using $1/g=4c$. The point set descriptions \eqref{eq:FB} are invariant under signed permutations, and so are their duals. The minimal vectors of $F$ are $2^{-1/3}(\pm1,\pm1,0)$ and permutations, and those of $B$ are $2^{-2/3}(\pm1,\pm1,\pm1)$.
\end{proof}

\subsection{Iwasawa coordinates}
For $p=(d_1,d_2,t_{12},t_{13},t_{23})$ with $d_1,d_2>0$ put $d_3=(d_1d_2)^{-1}$ and
\begin{equation}\label{eq:Q}
Q(p)=R^{\mathsf T}\diag(d_1,d_2,d_3)R,\qquad
R=\begin{pmatrix}1&t_{12}&t_{13}\\0&1&t_{23}\\0&0&1\end{pmatrix},
\end{equation}
so that $Q(p)[n]=d_1(n_1+t_{12}n_2+t_{13}n_3)^2+d_2(n_2+t_{23}n_3)^2+d_3n_3^2$ and $\det Q(p)=1$. Every unit-determinant Gram matrix is of this form. The exact centres
\begin{equation}\label{eq:centres}
p_F=\bigl(t,\tfrac34t,\tfrac12,\tfrac12,\tfrac13\bigr),\qquad
p_B=\bigl(\tfrac34t^2,\tfrac23t^2,\tfrac13,\tfrac13,-\tfrac12\bigr)
\end{equation}
satisfy $Q(p_F)=Y_F$ and $Q(p_B)=Y_B$. They involve the algebraic number $t=2^{1/3}$ and are enclosed by rational intervals in all computations.

\section{The positive Ewald representation}\label{sec:ewald}

The Epstein series \eqref{eq:E} diverges for $s\le3/2$, so every comparison in the critical interval has to be made through an analytic continuation. In this section we derive the representation used throughout the paper, a sum of positive and rapidly decaying terms over a lattice and its dual, and we record the properties of its kernel and the tail bounds that make finite computations rigorous.

\subsection{The kernel}
For real $a$ and $x>0$ let
\begin{equation}\label{eq:G}
G(a,x)=\int_1^\infty e^{-xt}t^{a-1}\,dt = x^{-a}\Gamma(a,x).
\end{equation}

\begin{lemma}\label{lem:G}
For $x>0$ and real $a$:
\begin{enumerate}
\item $G(a,x)>0$; $G$ is increasing and convex in $a$ and decreasing in $x$;
\item $\partial_x^jG(a,x)=(-1)^jG(a+j,x)$ and $\partial_a^jG(a,x)=\int_1^\infty e^{-xt}t^{a-1}(\log t)^j\,dt$;
\item $G(a+1,x)=\bigl(aG(a,x)+e^{-x}\bigr)/x$;
\item if $a\le A$ with $A\in\{1,2,3\}$, then $G(a,x)\le G(A,x)$, and $G(1,x)=e^{-x}/x$, $G(2,x)=e^{-x}(x^{-1}+x^{-2})$, $G(3,x)=e^{-x}(x^{-1}+2x^{-2}+2x^{-3})$;
\item $G(\frac12,\pi q)=\operatorname{erfc}(\sqrt{\pi q})/\sqrt q$, $G(1,\pi q)=e^{-\pi q}/(\pi q)$ and $G(0,x)=E_1(x)$.
\end{enumerate}
\end{lemma}

\begin{proof}
All statements follow from the integral representation: differentiation under the integral sign is justified by the factor $e^{-xt}$; $t^{a-1}=e^{(a-1)\log t}$ is increasing and convex in $a$ for $t\ge1$; (3) is integration by parts; (4) uses $t^{a-1}\le t^{A-1}$ for $t\ge1$ and an explicit integration; (5) is a substitution.
\end{proof}

\subsection{Continuation and duality}
For a positive definite $Y$ with $\det Y=1$ and $s\in\C$ define
\begin{equation}\label{eq:H}
H_s(Y)=\sum_{m\in\Z^3\setminus\{0\}}\Bigl[G\bigl(s,\pi Y[m]\bigr)+G\bigl(\tfrac32-s,\pi Y^{-1}[m]\bigr)\Bigr].
\end{equation}

For a lattice $L$ with Gram matrix $Y$ we also write $H_s(L)=H_s(Y)$; this does not depend on the choice of basis by Proposition~\ref{prop:ewald} below. In particular $H_s(F)=H_s(Y_F)$ and $H_s(B)=H_s(Y_B)$, and we use the lattice notation throughout.

\begin{proposition}\label{prop:ewald}
The series \eqref{eq:H} converges absolutely and locally uniformly in $(s,Y)$, together with all its derivatives. $H_s(Y)$ is entire in $s$ and smooth in $Y$; it satisfies $H_s(U^{\mathsf T}YU)=H_s(Y)$ for $U\in\GL_3(\Z)$ and
\begin{equation}\label{eq:dual}
H_s(Y)=H_{3/2-s}(Y^{-1}).
\end{equation}
Moreover
\begin{equation}\label{eq:ewald}
\pi^{-s}\Gamma(s)E_Y(s)=\frac1{s-3/2}-\frac1s+H_s(Y)
\end{equation}
as an identity of meromorphic functions, where $E_Y(s)=\sum_{m\ne0}Y[m]^{-s}$ is the Epstein zeta function of the lattice with Gram matrix $Y$. Consequently:
\begin{enumerate}
\item for $0<s<3/2$, $E_Y(s)=\frac{\pi^s}{\Gamma(s)}\bigl[\frac1{s-3/2}-\frac1s+H_s(Y)\bigr]$ with $\frac{\pi^s}{\Gamma(s)}>0$, so $E_Y(s)$ and $H_s(Y)$ have the same minimizers and the same equality classes;
\item $\FP_{s=3/2}E_Y=2\pi\bigl[H_{3/2}(Y)-\frac23+\log\pi-\psi(\frac32)\bigr]$, with $\psi=\Gamma'/\Gamma$;
\item $E_Y(0)=-1$ and $E_Y'(0)=H_0(Y)-\frac23-\gamma-\log\pi$, with $\gamma$ Euler's constant.
\end{enumerate}
\end{proposition}

\begin{proof}
On a compact set of shapes there is $\lambda>0$ with $Y[m],Y^{-1}[m]\ge\lambda|m|^2$. For $\Re a$ in a bounded set, $|G(a,x)|\le C e^{-x/2}$ for $x\ge\pi\lambda$, and the number of $m$ with $\norm m_\infty=k$ is $24k^2+2$. Hence the series converges absolutely and uniformly. The same argument applies to every derivative in $s$ and $Y$, since these only introduce powers of $\log t$, of $t$ and of $|m|$. Reindexing by $U$ gives the invariance, and exchanging the two sums gives \eqref{eq:dual}.

For \eqref{eq:ewald} let $\Theta_Y(t)=\sum_{m\in\Z^3}e^{-\pi tY[m]}$. The Fourier transform of $x\mapsto e^{-\pi tx^{\mathsf T}Yx}$ is $t^{-3/2}e^{-\pi\xi^{\mathsf T}Y^{-1}\xi/t}$ when $\det Y=1$, so Poisson summation gives
\begin{equation}\label{eq:poisson}
\Theta_Y(t)=t^{-3/2}\,\Theta_{Y^{-1}}(1/t).
\end{equation}
For $\Re s>3/2$, absolute convergence justifies exchanging sum and integral in $\pi^{-s}\Gamma(s)E_Y(s)=\int_0^\infty(\Theta_Y(t)-1)t^{s-1}dt$. Split the integral at $t=1$. On $(0,1)$ write $\Theta_Y(t)-1=(t^{-3/2}-1)+t^{-3/2}(\Theta_{Y^{-1}}(1/t)-1)$ by \eqref{eq:poisson}. The first term integrates to $\frac1{s-3/2}-\frac1s$, and the substitution $t\mapsto1/t$ turns the second into $\int_1^\infty(\Theta_{Y^{-1}}(t)-1)t^{1/2-s}dt$. Inserting the theta series and using Tonelli's theorem gives \eqref{eq:ewald} on $\Re s>3/2$. The right-hand side is meromorphic on $\C$, with possible poles only at $s=0$ and $s=3/2$, and the pole at $0$ is cancelled by that of $\Gamma$. Hence \eqref{eq:ewald} holds on $\C$ by uniqueness of meromorphic continuation.

For $0<s<3/2$ both $\pi^s$ and $\Gamma(s)$ are positive and the rational terms do not depend on $Y$, which gives (1). Item (2) follows from $\pi^{3/2}/\Gamma(3/2)=2\pi$ and the expansion of $\pi^s/\Gamma(s)$ at $s=3/2$. Item (3) follows from $1/\Gamma(s)=s+\gamma s^2+O(s^3)$.
\end{proof}

\begin{remark}[Normalization and the Coulomb point]\label{rem:coulomb}
At $s=1/2$ the prefactor equals $1$ and Lemma~\ref{lem:G}(5) gives the classical Ewald form
\[
E_L(\tfrac12)=H_{1/2}(Y)-3=\sum_{m\ne0}\frac{\operatorname{erfc}(\sqrt{\pi Y[m]})}{\sqrt{Y[m]}}+\sum_{m\ne0}\frac{e^{-\pi Y^{-1}[m]}}{\pi Y^{-1}[m]}-3 .
\]
This is the renormalized Coulomb energy of~\cite{MuratovNovaga2026}, without a factor $1/2$. For BCC, $E_B(\frac12)=-2.8884615030539401\ldots$, and our independent 200-bit evaluation with rigorous tails lies inside the interval stated in~\cite[Lemma~2]{MuratovNovaga2026}.
\end{remark}

Every finite truncation of \eqref{eq:H} with real $s$ is a lower bound for $H_s(Y)$. This positivity is what makes finite computations conclusive for competitors. For the reference lattices, by contrast, we need upper bounds, and these must include the infinite tail.

\subsection{Tail bounds}
We use the following elementary lemma repeatedly; its proof is given in Appendix~\ref{app:elem}.

\begin{lemma}\label{lem:tail}
Let $A$ be positive definite with $A[m]\ge\alpha|m|^2$, let $N\ge1$, $K=N+1$, and let $f$ be positive and decreasing on $(0,\infty)$ such that $k\mapsto(24k^2+2)f(\alpha k^2)\,e^{\beta k^2}$ is nonincreasing for $k\ge K$ for some $\beta>0$. Then
\[
\sum_{\norm m_\infty>N}f(A[m])\le\frac{(24K^2+2)f(\alpha K^2)}{1-e^{-\beta(2K+1)}} .
\]
\end{lemma}

In applications $f$ is one of $x\mapsto G(a,\pi x)$, $J(a,\pi x)=\partial_aG(a,\pi x)$ or a derivative of these, $\beta=\pi\alpha$, and the monotonicity hypothesis follows from Lemma~\ref{lem:G}(4).

\section{The two reference branches}\label{sec:ref}

Every comparison in the proof is ultimately made with one of the two cubic lattices. In this section we show that both are critical points of $H_s$ for every exponent, and we certify how the difference between their energies depends on $s$. The latter is the quantitative form of the coexistence at $s=3/4$.

\begin{lemma}[Stationarity]\label{lem:stat}
For every real $s$, the restriction of $Y\mapsto H_s(Y)$ to $\{\det Y=1\}$ is stationary at $Y_F$ and at $Y_B$. Equivalently $\nabla_pH_s(Q(p))=0$ at $p=p_F$ and $p=p_B$.
\end{lemma}

\begin{proof}
A tangent vector to the unit-covolume shape space at $L=M\Z^3$ is realized by $M_\varepsilon=e^{\varepsilon S/2}M$ with $S$ symmetric and $\tr S=0$; then $M_\varepsilon^{-\mathsf T}=e^{-\varepsilon S/2}M^{-\mathsf T}$, and $\frac{d}{d\varepsilon}|e^{\pm\varepsilon S/2}v|^2=\pm v^{\mathsf T}Sv$ at $\varepsilon=0$. Differentiating \eqref{eq:H} term by term with Lemma~\ref{lem:G}(2),
\[
\frac{d}{d\varepsilon}\Big|_{\varepsilon=0}H_s=\tr\bigl[S(M_1-M_2)\bigr],
\]
where
\[
M_1=-\pi\sum_{v\in L\setminus0}G(s+1,\pi|v|^2)\,vv^{\mathsf T},\qquad
M_2=-\pi\sum_{w\in L^*\setminus0}G(\tfrac52-s,\pi|w|^2)\,ww^{\mathsf T}.
\]
For $L\in\{F,B\}$ the symmetry of Lemma~\ref{lem:dualFB} makes $M_1-M_2$ commute with all signed permutations, hence a multiple of the identity, and the derivative vanishes because $\tr S=0$.
\end{proof}

Stationarity holds for the full series. Finite cube truncations are in general not stationary, because the cube $\{\norm m_\infty\le N\}$ is not invariant under the integral changes of basis that realize the symmetries. The local argument of Section~\ref{sec:local} never assumes otherwise.

Let $D(s)=H_s(B)-H_s(F)$. By \eqref{eq:dual} and Lemma~\ref{lem:dualFB},
\begin{equation}\label{eq:Dodd}
D(s)=-D(\tfrac32-s),\qquad D(\tfrac34)=0 .
\end{equation}
The zero at $s=3/4$ is exact; it is not a numerical observation.

\begin{proposition}[Reference crossing]\label{prop:crossing}
For all $s\in I=[3/4,3/2]$,
\[
\frac{3}{5000}<D'(s)<\frac{9}{10000}.
\]
Consequently $\frac{3}{5000}|s-\frac34|<|D(s)|<\frac{9}{10000}|s-\frac34|$ for $s\in[0,\frac32]\setminus\{\frac34\}$, and $D(s)$ has the sign of $s-\frac34$.
\end{proposition}

\begin{proof}
Let $J(a,x)=\partial_aG(a,x)$. By \eqref{eq:dual}, $H_s(B)=\sum_{m\ne0}[G(s,q_B)+G(b,q_I)]$ and $H_s(F)=H_s(Y_B^{-1})=\sum_{m\ne0}[G(s,q_I)+G(b,q_B)]$, where $b=\frac32-s$, $q_B=\pi Y_B[m]$ and $q_I=\pi Y_B^{-1}[m]$. Differentiating,
\[
D'(s)=\sum_{m\ne0}\bigl[J(s,q_B)+J(b,q_B)-J(s,q_I)-J(b,q_I)\bigr].
\]
By Lemma~\ref{lem:G}(1), $J$ is increasing in $a$ and decreasing in $x$, and convexity of $G$ in $a$ gives, for any $h>0$,
\[
\frac{G(a,x)-G(a-h,x)}h\le J(a,x)\le\frac{G(a+h,x)-G(a,x)}h .
\]
We partition $I$ into $75$ consecutive rational intervals. On each, positive terms are bounded below and negative terms above using the appropriate endpoints of the ranges of $s$ and $b$, with $h=10^{-8}$; the sum is taken exactly over $\norm m_\infty\le8$, grouping vectors by the value of $Y_B[m]$. The matrices $Y_B$ and $Y_B^{-1}$ satisfy $Y\succeq\frac6{25}I$, as verified by Sylvester's criterion in ball arithmetic. For $0\le a\le\frac32$ and $t\ge1$ we have $t^{a-1}\log t\le t^2$, hence $J(a,x)\le G(3,x)$, and Lemma~\ref{lem:tail} with $\alpha=\frac6{25}$ bounds each of the four tails. The resulting enclosures of $D'$ lie in $[6.354\times10^{-4},8.790\times10^{-4}]$ on every subinterval. The remaining claims follow from \eqref{eq:Dodd}.
\end{proof}

\begin{table}[t]
\centering\small
\caption{Reference values (floating-point, rounded; for orientation only). By \eqref{eq:dual}, $H_s(B)=H_{3/2-s}(F)$; the proof uses only certified enclosures.}\label{tab:values}
\begin{tabular}{@{}c c c c c c@{}}
\toprule
$s$ & $H_s(F)$ & $H_s(B)$ & $D(s)$ & $E_F(s)$ & $E_B(s)$\\
\midrule
$1/4$ & $0.1125580$ & $0.1121948$ & $-3.63\times10^{-4}$ & $-1.721243$ & $-1.721377$\\
$1/2$ & $0.1117179$ & $0.1115385$ & $-1.79\times10^{-4}$ & $-2.888282$ & $-2.888462$\\
$3/4$ & $0.1113802$ & $0.1113802$ & $0$ & $-4.920602$ & $-4.920602$\\
$1$ & $0.1115385$ & $0.1117179$ & $+1.79\times10^{-4}$ & $-9.074369$ & $-9.073806$\\
$5/4$ & $0.1121948$ & $0.1125580$ & $+3.63\times10^{-4}$ & $-21.63146$ & $-21.62978$\\
$3/2$ & $0.1133598$ & $0.1139155$ & $+5.56\times10^{-4}$ & $3.486747^{*}$ & $3.490239^{*}$\\
\bottomrule
\multicolumn{6}{@{}l}{\footnotesize $^{*}$ finite parts $\FP E$ at $s=3/2$.}
\end{tabular}
\end{table}

Table~\ref{tab:values} lists reference values. The numbers illustrate how small the margins are: at the Coulomb point the relative difference between $E_F$ and $E_B$ is about $6\times10^{-5}$. A floating-point evaluation also shows that the Hessians $\nabla_p^2H_s(Q(p))$ at $p_F$ and $p_B$ have smallest eigenvalues between $0.045$ and $0.063$ for $s\in\{\frac34,\frac32\}$. The certified constant $\frac1{250}$ used below is an order of magnitude smaller, which leaves room for the uniform tail and Taylor errors.

\section{Reduction and the cusp}\label{sec:cusp}

The space of unit-covolume lattices is not compact: a lattice can degenerate by developing a very short vector. In this section we choose a reduced basis for every lattice, show that degenerating lattices cannot compete with FCC, uniformly in $s$, and cover the remaining reduced shapes by finitely many boxes.

\begin{lemma}[Reduced bases]\label{lem:reduced}
Every unit-covolume lattice $L$ has a basis $b_1,b_2,b_3$ with the following two properties: $b_1$ is a shortest nonzero vector of $L$, and the projection of $b_2$ onto $b_1^\perp$ is a shortest nonzero vector of the projection of $L$ onto $b_1^\perp$. Its Gram matrix is $Q(p)$, as in \eqref{eq:Q}, with $0\le t_{12},t_{23}\le\frac12$ and $0\le t_{13}\le1$. With $y_1=d_1/d_2$ and $y_2=d_2/d_3$ these parameters satisfy
\begin{equation}\label{eq:reduction}
\begin{aligned}
1&\le t_{12}^2+y_1^{-1}, &
1&\le t_{13}^2+y_1^{-1}(t_{23}^2+y_2^{-1}),\\
1&\le (t_{13}-1)^2+y_1^{-1}(t_{23}^2+y_2^{-1}), &
1&\le (t_{12}-t_{13})^2+y_1^{-1}((1-t_{23})^2+y_2^{-1}),\\
1&\le (1+t_{12}-t_{13})^2+y_1^{-1}((1-t_{23})^2+y_2^{-1}), &
1&\le t_{23}^2+y_2^{-1}.
\end{aligned}
\end{equation}
In particular $d_2\ge\frac34d_1$, $d_3\ge\frac34d_2$ and $d_1\le\frac43$.
\end{lemma}

\begin{proof}
A shortest nonzero vector $b_1$ of $L$ is primitive, since otherwise dividing it by an integer would give a shorter lattice vector, and so it extends to a basis. The projection of $L$ to $b_1^\perp$ is a two-dimensional lattice. Lift a shortest nonzero (hence primitive) vector of it to $b_2\in L$ and complete $b_1,b_2$ to a basis $b_1,b_2,b_3$. Adding integer multiples of $b_1$ to $b_2$, and of $b_2$ and $b_1$ to $b_3$, together with sign changes of $b_2$ and $b_3$, places $t_{12},t_{23}\in[0,\frac12]$ and $t_{13}\in[0,1]$ without changing $b_1$ or the projection of $b_2$.

Comparing $|b_1|^2$ with $|b_2|^2$, $|b_3|^2$, $|b_3-b_1|^2$, $|b_3-b_2|^2$ and $|b_3-b_2-b_1|^2$, and dividing by $d_1$, gives the first five inequalities in \eqref{eq:reduction}; comparing the projected lengths of $b_2$ and $b_3$ gives the last. Using $t_{12},t_{23}\le\frac12$ in the first and last inequalities gives $d_2\ge\frac34d_1$ and $d_3\ge\frac34d_2$, hence $1=d_1d_2d_3\ge\frac{27}{64}d_1^3$.
\end{proof}

Applied to $L^*$, Lemma~\ref{lem:reduced} shows that every unit-covolume lattice has a nonzero dual vector of squared length at most $\frac43$.

\begin{proposition}[Uniform cusp exclusion]\label{prop:cusp}
If $L$ has a nonzero vector of squared length at most $\frac23$, then $H_s(Y)>H_s(F)+\frac1{2000}$ for every $s\in I$.
\end{proposition}

\begin{proof}
Keep a shortest vector of $L$ and its negative in the first sum of \eqref{eq:H}, and a dual vector of squared length at most $\frac43$ and its negative in the second sum. Since $G$ increases in $a$ and decreases in $x$, and since $s\ge\frac34$ and $\frac32-s\ge0$,
\[
H_s(Y)\ge 2G(\tfrac34,\tfrac{2\pi}3)+2G(0,\tfrac{4\pi}3)=0.1140444088\ldots>\tfrac{57}{500}.
\]
For the upper bound, $s\mapsto H_s(F)$ is convex by Lemma~\ref{lem:G}(1), so on $I$ it is bounded by its values at the endpoints. Since $(\frac38)^3<c^3=\frac14<(\frac23)^3$, both $Y_F$ and $Y_F^{-1}$ satisfy $Y\succeq\frac38I$. Lemma~\ref{lem:G}(4) gives $G(a,x)\le G(2,x)$ for $a\le\frac32$, and Lemma~\ref{lem:tail} with $N=6$ bounds each tail by $2\times10^{-24}$. Ball arithmetic then gives $H_{3/4}(F)<0.11139$ and $H_{3/2}(F)<0.11336$, so $H_s(F)<\frac{227}{2000}$ on $I$. Finally $\frac{57}{500}-\frac{227}{2000}=\frac1{2000}$.
\end{proof}

\begin{remark}\label{rem:cusp}
A single short vector does not suffice uniformly in $s$: $2G(\frac34,\frac{2\pi}3)=0.10803\ldots<H_{3/4}(F)=0.11138\ldots$. The fixed-exponent argument used at the Coulomb point therefore does not transfer to the whole interval, and the dual contribution is needed.
\end{remark}

For the remaining lattices the shortest squared length satisfies $d_1>\frac23$, and \eqref{eq:reduction} implies
\begin{equation}\label{eq:compact}
y_1,y_2\le\tfrac43,\qquad y_1^2y_2=d_1^3\ge\tfrac8{27},\qquad y_1\ge\tfrac{\sqrt2}3,\qquad y_2\ge\tfrac{8}{27y_1^2}.
\end{equation}
Hence a compact set of parameters contains a representative of every remaining isometry class. Uniqueness of representatives is neither claimed nor needed.

\subsection{Initial boxes}\label{sec:roots}
We now describe the finite covering of this compact set. Divide $[0,\frac12]$, $[0,1]$ and $[0,\frac12]$ into $5$, $11$ and $5$ equal intervals for $t_{12}$, $t_{13}$ and $t_{23}$. For an interval $J$ let $S(J)=\max_{t\in J}t^2$, and for $r>0$ let $r^\uparrow=\lceil100r\rceil/100$. For each triple $(J_{12},J_{13},J_{23})$ put $y^{\max}=\bigl((1-S(J_{12}))^{-1}\bigr)^\uparrow$; the first inequality in \eqref{eq:reduction} shows $y_1\le y^{\max}$, and \eqref{eq:compact} shows $y_1\ge\frac{47}{100}$. Cover $[\frac{47}{100},y^{\max}]$ by consecutive intervals $[\eta_-,\eta_+]$ of width $\frac1{10}$ ending at $y^{\max}$. For each of them let
\begin{align*}
A_1&=\max\{1-S(J_{12}-J_{13}),\,1-S(1+J_{12}-J_{13})\},\qquad
A_2=\max\{1-S(J_{13}),\,1-S(J_{13}-1)\},\\
\Lambda&=\max\{\eta_-A_1-S(J_{23}-1),\ \eta_-A_2-S(J_{23}),\ 1-S(J_{23})\},
\end{align*}
and $\ell=8/(27\eta_+^2)$, $u=1/\Lambda$. Each inequality used here is a consequence of \eqref{eq:reduction}, so every admissible $y_2$ lies in $[\ell,u]$. If $u<\ell$ the pair is discarded; otherwise $[\ell,u^\uparrow]$ is covered by consecutive intervals of width $\frac1{10}$ ending at $u^\uparrow$. All these operations are exact rational computations, and $A_1,A_2\ge0$, $\Lambda>0$ are checked exactly.

For evaluation we use the coordinates $x_i=y_i^{1/3}$, in which $d_1=x_1^2x_2$, $d_2=x_2/x_1$ and $d_3=(x_1x_2^2)^{-1}$, so that $\det Q=1$ holds identically and is never replaced by an interval test. Cube-root endpoints are enclosed in ball arithmetic and rounded outward to dyadic rationals. When the lower end of $J_{13}$ exceeds $\frac12$, the interval is shifted by $-1$; this is the change of basis $b_3\mapsto b_3-b_1$, which preserves both minimality properties of Lemma~\ref{lem:reduced}. The result is a list of 13,151 boxes $\cP_1,\ldots,\cP_{13151}$ in the coordinates $(x_1,x_2,t_{12},t_{13},t_{23})$. An independent program regenerates the list from these rules in exact rational arithmetic and checks that the stored dyadic endpoints enclose the cube-root coordinates.

\begin{lemma}\label{lem:cover}
Every unit-covolume lattice whose shortest squared length exceeds $\frac23$ has a reduced Gram matrix $Q(p)$, in the sense of Lemma~\ref{lem:reduced} and up to the shift of $t_{13}$, with $p$ in $\bigcup_j\cP_j$.
\end{lemma}

\section{Local energy growth at FCC and BCC}\label{sec:local}

Near the two cubic lattices the energy differences are too small to be resolved by subdivision, and we use a local argument instead. Write $H_s(p)=H_s(Q(p))$ and $H_{s,N}(p)$ for the truncation of \eqref{eq:H} to $\norm m_\infty\le N$.

\begin{proposition}[Local energy growth]\label{prop:local}
For $C\in\{F,B\}$, all $s\in I$, and all $p$ with $\norm{p-p_C}_\infty\le\frac1{100}$,
\begin{equation}\label{eq:LG}
H_s(p)-H_s(p_C)\ge\frac1{500}\norm{p-p_C}_2^2 .
\end{equation}
\end{proposition}

The proof has an analytic part and a computational part.

\subsection{Reduction to a matrix inequality}
Put $\Delta=p-p_C$. By Lemma~\ref{lem:stat} and Taylor's formula with integral remainder for the full function,
\begin{equation}\label{eq:K}
H_s(p)-H_s(p_C)=\tfrac12\Delta^{\mathsf T}K\Delta,\qquad K=2\int_0^1(1-u)\,\nabla_p^2H_s(p_C+u\Delta)\,du .
\end{equation}
It therefore suffices to show $K\succeq\frac1{250}I_5$. Decompose $K=K_N+K_{\rm tail}$ according to $H_s=H_{s,N}+(H_s-H_{s,N})$ with $N=6$. If the tail Hessian has operator norm at most $\varepsilon$ on the box, then so does $K_{\rm tail}$, because $2\int_0^1(1-u)\,du=1$. The tail bound follows from Lemma~\ref{lem:tail} applied to the second derivatives, which by the chain rule are combinations of $G(a+1,\pi q)$ and $G(a+2,\pi q)$ with polynomial coefficients in $m$, using a uniform spectral lower bound $\frac15$ for $Q(p)$ and $Q(p)^{-1}$ on the box. It gives $\varepsilon<\frac1{200}-\frac1{250}$.

\subsection{The finite part}
Note that $K_N$ cannot be replaced by the Hessian at a single point, and the gradient of $H_{s,N}$ at $p_C$ need not vanish. We apply Taylor's formula to the finite Hessian along the segment:
\begin{equation}\label{eq:KN}
K_N=H_0+\tfrac13\sum_k\Delta_kT_k+\mathcal R,\qquad
|\mathcal R_{ij}|\le\tfrac1{12}\sum_{k,l}\rho_k\rho_l\sup_{\rm box}|U_{ijkl}|,
\end{equation}
where $H_0=\nabla^2H_{s,N}(p_C)$, $T_k=\partial_k\nabla^2H_{s,N}(p_C)$, $U$ is the fourth derivative of $H_{s,N}$, and $\rho_k=\frac1{100}$. The constants are $2\int_0^1(1-u)u\,du=\frac13$ and $2\int_0^1(1-u)\frac{u^2}2\,du=\frac1{12}$. All derivatives are computed exactly from \eqref{eq:Q} by the chain rule for $f(q(p))$ with $f(q)=G(a,\pi q)$, using $f^{(k)}(q)=(-\pi)^kG(a+k,\pi q)$; at fourth order this involves fifteen terms indexed by the set partitions of four labelled indices. The generated formulas were cross-checked against symbolic differentiation for all index patterns.

Fix a rational unit upper-triangular matrix $P$. Applying the congruence $P^{\mathsf T}(\cdot)P$ to the first two tensor indices before taking absolute values, we enclose $P^{\mathsf T}(K_N-\frac1{200}I)P$ by an interval matrix. On each of $150$ subintervals of $I$, for each of the two lattices, interval $LDL^{\mathsf T}$ factorization of this enclosure has positive pivots. Hence $K_N\succeq\frac1{200}I$, and so $K\succeq(\frac1{200}-\varepsilon)I\succeq\frac1{250}I$. This proves Proposition~\ref{prop:local}. \qed

\begin{remark}
Inequality \eqref{eq:LG} is a quadratic growth bound for the energy. It does not assert that $\nabla_p^2H_s$ is positive definite at every point of the box. A separate certificate does give pointwise positivity $\nabla_p^2H_s\succeq\frac1{250}I$ on the smaller box $\norm{p-p_C}_\infty\le\frac1{400}$; the larger radius $\frac1{100}$ obtained from the fourth-order argument reduces the size of the exterior computation considerably. The constant $\frac1{500}$ refers to the coordinates $p$. It is not a physical elastic modulus.
\end{remark}

\section{The exterior certificate}\label{sec:exterior}

It remains to compare FCC with all reduced lattices that lie outside the cusp and outside the two local neighbourhoods of Section~\ref{sec:local}. This is done by a finite computation. We first fix the arithmetic conventions, then state the inequalities that are verified on the individual pieces of the subdivision, and finally describe the resulting certificate.

\subsection{Conventions}
Interval and ball computations use the Arb library~\cite{Johansson2017} with outward rounding at 128 bits for leaf predicates and 160 bits for the local certificates. Box endpoints, split points, integer witnesses and matrices are exact rationals. A predicate is \emph{accepted} on a box only if an exact rational comparison of the outward-rounded result succeeds; failures, exceptions and exhausted budgets are never accepted.

For each initial box $\cP_j$ the product $\cP_j\times I$ is subdivided by exact bisection into a finite binary tree. The two closed children of a node cover the parent; overlap on boundaries is allowed and missing branches are not. Each leaf $\cB=\cB_{\rm shape}\times[s_-,s_+]$ carries a label whose meaning is a statement about every point of $\cB$.

\subsection{Leaf predicates}
Each leaf is accepted on the basis of one of four kinds of statements. The first excludes boxes that contain no reduced Gram matrix; the second and third prove the energy inequality on the whole leaf; the fourth hands the leaf to the local analysis of Section~\ref{sec:local}.

\begin{lemma}[Predicate R]\label{lem:R}
Suppose there are a nonzero $m\in\Z^3$ and one of the minimality conditions underlying \eqref{eq:reduction}, of the form $Q(p)[m]-d_1\ge0$ or the projected analogue, such that the normalized residual $(Q(p)[m]-d_1)/d_2$ (respectively its projected version) has a negative rational upper bound on $\cB_{\rm shape}$. Then $\cB$ contains no reduced representative.
\end{lemma}

\begin{proof}
Division by $d_2>0$ does not change signs, and a reduced representative satisfies the condition. In the stored coordinates the residual becomes $x_1^3(A^2-1)+B^2+m_3^2x_2^{-3}$, with $A=m_1+t_{12}m_2+t_{13}m_3$ and $B=m_2+t_{23}m_3$, whose interval evaluation avoids repeated occurrences of the scale variables.
\end{proof}

An R leaf makes no statement about the energy. The witness is re-evaluated in exact rational interval arithmetic before acceptance.

\begin{lemma}[Predicate D]\label{lem:D}
Let $\underline h$ be a lower bound for $H_{s,N}(Q(p))$ on $\cB$, obtained by evaluating each term at the smallest kernel order (that is, $s_-$ in the first sum and $\frac32-s_+$ in the second) and the largest value of the quadratic form on $\cB_{\rm shape}$. Let $\overline h_F\ge\max_{s\in[s_-,s_+]}H_s(F)$, including the infinite tail. If $\underline h>\overline h_F$, then $H_s(Y)>H_s(F)$ on $\cB$.
\end{lemma}

\begin{proof}
This follows from positivity of the omitted terms and Lemma~\ref{lem:G}(1). The maximum of $H_s(F)$ over $[s_-,s_+]$ is attained at an endpoint by convexity in $s$.
\end{proof}

Most leaves require more than monotonicity. The next two lemmas allow a Taylor bound in the shape variables and a chord bound in $s$.

\begin{lemma}[Shape Taylor bound]\label{lem:taylor}
Let $f$ be $C^2$ on a box $c+R[-1,1]^5$ with $R=\diag(r_i)$, let $g=R\nabla f(c)$, and suppose $R\nabla^2f(x)R\succeq\mathsf B$ for all $x$ in the box, where $\mathsf B$ is a rational symmetric matrix. If $\mathsf C=\mathsf B+\tau I\succ0$ for some $\tau\ge0$, then for every $z_0\in\Q^5$,
\[
\min_{x\in\text{box}}f(x)\ \ge\ f(c)-\tfrac12z_0^{\mathsf T}\mathsf Cz_0-\textstyle\sum_i|g_i+(\mathsf Cz_0)_i|-\tfrac{5\tau}2 .
\]
\end{lemma}

\begin{proof}
Taylor's formula gives $f(c+Rz)\ge f(c)+g^{\mathsf T}z+\frac12z^{\mathsf T}\mathsf Bz$ for $|z_i|\le1$. Since $\frac12z^{\mathsf T}\mathsf Cz\ge\frac12z_0^{\mathsf T}\mathsf Cz_0+(\mathsf Cz_0)^{\mathsf T}(z-z_0)$ by convexity, and $\frac12\tau|z|^2\le\frac52\tau$, the bound follows by minimizing a linear function over the cube.
\end{proof}

The choice of $z_0$ (by a few steps of coordinate descent) affects only the quality of the bound, not its validity. The positivity $\mathsf C\succ0$ is verified by exact rational $LDL^{\mathsf T}$ factorization. A Gershgorin-type one-dimensional bound is used as an alternative, and the larger of the two lower bounds is kept.

\begin{lemma}[Chord bound]\label{lem:chord}
If $h\in C^2[s_-,s_+]$ and $h''\le M$ with $M\ge0$, then $h(s)\ge\min\{h(s_-),h(s_+)\}-\frac M8(s_+-s_-)^2$.
\end{lemma}

\begin{proof}
The function $h(s)+\frac M2(s-s_-)(s_+-s)$ is concave and therefore bounded below by its endpoint values, and $(s-s_-)(s_+-s)\le\frac14(s_+-s_-)^2$.
\end{proof}

\begin{lemma}[Predicate T]\label{lem:T}
For fixed $Y$ let $h_Y(s)=H_{s,N}(Y)-H_s(C)+\ell(s)$, where either $C=F$ and $\ell=0$, or $C=B$ and $\ell(s)=\frac3{5000}(s-\frac34)$. Then $H_s(Y)-H_s(F)\ge h_Y(s)$ for $s\in I$. Suppose that, on $\cB$, lower bounds $\underline h(s_\pm)$ for the endpoint values $h_Y(s_\pm)$ are obtained from Lemma~\ref{lem:taylor} applied to $H_{s_\pm,N}$, with $H_{s_\pm}(C)$ bounded above including the infinite tail. Suppose further that $h_Y''\le M$ on $\cB$ and
\[
\min\{\underline{h}(s_-),\underline{h}(s_+)\}-\tfrac M8(s_+-s_-)^2>0,
\]
then $H_s(Y)>H_s(F)$ on $\cB$.
\end{lemma}

\begin{proof}
For $C=F$ the first claim is positivity of the omitted terms. For $C=B$ it also uses $H_s(B)-H_s(F)=D(s)\ge\ell(s)$ from Proposition~\ref{prop:crossing}. For the curvature, $\partial_s^2G(s,x)$ and $\partial_s^2G(\frac32-s,x)$ are positive integrals of $\log^2t$, so $\partial_s^2H_s(C)\ge0$ and $h_Y''\le\partial_s^2H_{s,N}(Y)$, which is bounded above on $\cB$ by Lemma~\ref{lem:G}. In the relative variant the terms of $H_{s,N}(Y)$ are paired with those of $H_{s,N}(C)$ computed in the same index set after the integral change of basis $U$ that brings $Y_C$ close to $Y$. The full reference sum is invariant under $U$, and the remaining reference tail is nonnegative, so it may be dropped from the upper bound for $h_Y''$. Lemma~\ref{lem:chord} completes the proof.
\end{proof}

The cube $\{\norm m_\infty\le N\}$ is not invariant under a general $U\in\GL_3(\Z)$. The relative variant therefore never uses invariance of a finite truncation; only the full reference sum is moved by $U$. The accepted matrices have the form $U=\left(\begin{smallmatrix}1&0&n\\0&1&k\\0&0&e\end{smallmatrix}\right)$ with $k,n\in\Z$ and $e=\pm1$, and the identity $U^{\mathsf T}Q(p)U=Q(p')$ was verified symbolically.

\begin{lemma}[Predicate L]\label{lem:L}
If an explicit $U\in\GL_3(\Z)$ maps $Q(\cB_{\rm shape})$ into $\{Q(p):\norm{p-p_C}_\infty\le\frac1{100}\}$ for some $C\in\{F,B\}$, then Proposition~\ref{prop:local} applies on $\cB$.
\end{lemma}

\subsection{The forest}
Applying these predicates adaptively, and bisecting a box whenever none of them applies, produces the following certificate.
\begin{proposition}\label{prop:forest}
The forest over the 13,151 initial boxes has 139,919 nodes, of which 63,384 are split nodes and 76,535 are leaves, and every leaf satisfies its label. The leaves are distributed as in Table~\ref{tab:leaves}.
\end{proposition}

\begin{table}[t]
\centering\small
\caption{Leaves of the final forest by predicate.}\label{tab:leaves}
\begin{tabular}{@{}l l r@{}}
\toprule
label & criterion & leaves\\
\midrule
R & reduced-domain exclusion (Lemma~\ref{lem:R}) & 4,639\\
D & direct lower bound (Lemma~\ref{lem:D}) & 9,498\\
T & first- or second-order shape bound and chord in $s$ (Lemma~\ref{lem:T}), relative to FCC & 48,961\\
T & as above, relative to a nearby reference with crossing compensation & 13,332\\
$\mathrm L_F$ & FCC local growth (Lemma~\ref{lem:L}) & 38\\
$\mathrm L_B$ & BCC local growth (Lemma~\ref{lem:L}) & 67\\
\midrule
 & total & 76,535\\
\bottomrule
\end{tabular}
\end{table}

\begin{figure}[t]
\centering
\includegraphics[width=\textwidth]{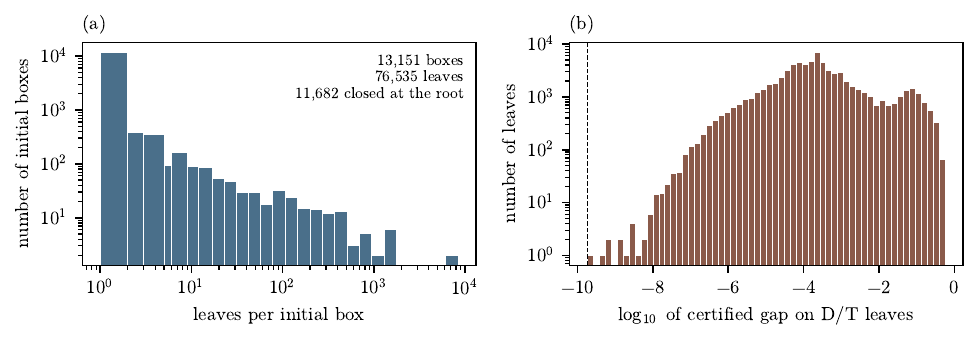}
\caption{Statistics of the final certificate. (a) Number of leaves per initial box; 11,682 of the 13,151 boxes are settled without subdivision, and the two boxes that contain the FCC and the BCC centre account for about one fifth of all leaves. (b) Distribution of the certified gaps $H_s(Y)-H_s(F)$ over all D and T leaves; the smallest value, $1.83\times10^{-10}$ (dashed), occurs for $s\in[\frac98,\frac{21}{16}]$.}\label{fig:cert}
\end{figure}

The leaves were found by an adaptive search, but the proof does not rely on the search. A separate replay program starts from the exact initial boxes and reconstructs every tree. It re-derives each split point and each child box, checks reachability and the absence of missing branches, and recomputes every leaf predicate from scratch. It also recomputes Propositions~\ref{prop:crossing}, \ref{prop:cusp} and~\ref{prop:local}, and checks that the source files are unchanged before and after each initial box. A third, read-only program performs no special-function evaluation; it checks the consistency of the replay output with the input data and the source files. The final replay took $1{,}334$ seconds on eight processes. Figure~\ref{fig:cert} shows the distribution of certificate sizes and exterior margins. Most initial boxes far from the cubic lattices are settled immediately. The boxes containing the two cubic lattices require deep subdivision: the local neighbourhoods of Proposition~\ref{prop:local} are small compared with these boxes, and the energy excess over FCC is small in the region around them. Across all exterior leaves, the certified gaps span nine orders of magnitude.

The distribution of the subdivision in shape and exponent is analysed in Appendix~\ref{app:geometry}.

\section{Proof of Theorem~\ref{thm:main}}\label{sec:proof}

We now combine the results of Sections~\ref{sec:ewald}--\ref{sec:exterior}. The argument has three steps: the comparison with FCC on $I$, the transfer to $0<s<3/4$ by duality, and the return from $H_s$ to the Epstein function.

\subsection{The interval \texorpdfstring{$I=[3/4,3/2]$}{I}}
Fix $s\in I$ and a unit-covolume lattice $L$ with Gram matrix $Y$. If $L$ has a nonzero vector of squared length at most $\frac23$, Proposition~\ref{prop:cusp} gives $H_s(Y)>H_s(F)$. Otherwise Lemma~\ref{lem:cover} gives a reduced Gram matrix $Q(p)\sim Y$ with $p\in\cP_j$ for some $j$. Then $(p,s)$ lies in some leaf $\cB$ of the tree over $\cP_j\times I$. The leaf cannot carry the label R, by Lemma~\ref{lem:R}. On D and T leaves, $H_s(Y)>H_s(F)$ by Lemmas~\ref{lem:D} and~\ref{lem:T}. On an $\mathrm L_F$ leaf, \eqref{eq:LG} gives $H_s(Y)\ge H_s(F)$, with equality only if the transformed parameter equals $p_F$, that is, only if $L$ is isometric to $F$. On an $\mathrm L_B$ leaf, \eqref{eq:LG} and Proposition~\ref{prop:crossing} give
\[
H_s(Y)-H_s(F)=\bigl[H_s(Y)-H_s(B)\bigr]+D(s)\ge\tfrac1{500}\norm{p'-p_B}_2^2+\tfrac{3}{5000}(s-\tfrac34),
\]
where $p'$ is the transformed parameter. This is positive for $s>\frac34$; for $s=\frac34$ it vanishes only if $L$ is isometric to $B$, and indeed $H_{3/4}(B)=H_{3/4}(F)$. Hence on $I$ the minimum of $H_s$ equals $H_s(F)$, attained exactly at FCC for $s>\frac34$ and exactly at FCC and BCC for $s=\frac34$.

\subsection{The interval \texorpdfstring{$0<s<3/4$}{0<s<3/4}}
Put $r=\frac32-s\in(\frac34,\frac32)$. By \eqref{eq:dual}, the previous step applied to $Y^{-1}$, and Lemma~\ref{lem:dualFB},
\[
H_s(Y)=H_r(Y^{-1})\ge H_r(F)=H_s(Y_F^{-1})=H_s(B),
\]
with equality if and only if $L^*$ is isometric to $F$, that is, if and only if $L$ is isometric to $B$. No estimate near $s=0$ is needed.

\subsection{Back to the Epstein function}
Proposition~\ref{prop:ewald}(1) transfers the statements for $0<s<\frac32$ from $H_s$ to $E_L(s)$, and Proposition~\ref{prop:ewald}(2) transfers the statement at $s=\frac32$ to the finite part. This completes the proof of Theorem~\ref{thm:main}. \qed

\section{Consequences}\label{sec:consequences}

The proof yields more than the identity of the minimizers. In this section we record three consequences: an independent proof of the height theorem of Sarnak and Str\"ombergsson, a description of how the two cubic branches cross, and a quantitative statement about lattices whose energy is close to the minimum. We end with a comparison with our earlier certificate for the Coulomb point.

\begin{corollary}[Height of flat tori]\label{cor:height}
Among unit-covolume lattices in $\R^3$, $E_L'(0)$ is uniquely minimized by BCC. Equivalently, the height $h(\R^3/L)=\zeta'_{\Delta}(0)=\log(4\pi^2)+E'_{L^*}(0)$ of the flat torus is uniquely minimized by FCC.
\end{corollary}
\begin{proof}
By Proposition~\ref{prop:ewald}(3), minimizing $E_L'(0)$ is the same as minimizing $H_0(Y)=H_{3/2}(Y^{-1})$, and Theorem~\ref{thm:main}(4) applies to $L^*$. The Laplace spectrum of $\R^3/L$ is $\{4\pi^2|w|^2:w\in L^*\}$, which gives the formula for the height~\cite{Chiu1997}.
\end{proof}
This is the three-dimensional height theorem of Sarnak and Str\"ombergsson~\cite{SarnakStrombergsson2006}, obtained here by a different certificate. Its agreement with our computation is a useful consistency check.

\begin{corollary}[Branch structure]\label{cor:envelope}
For $s\in[0,\frac32]$, the function $s\mapsto\min\{H_s(B),H_s(F)\}$ is symmetric under $s\mapsto\frac32-s$ and has a corner at $s=\frac34$ with derivative jump $-D'(\frac34)\in(-\frac9{10000},-\frac3{5000})$. For $0<s<\frac32$ both FCC and BCC are strict local minimizers of $E_L(s)$; in particular, the change of global minimizer at $s=\frac34$ is not caused by a loss of local stability of either lattice.
\end{corollary}
\begin{proof}
The first statement follows from \eqref{eq:Dodd} and Proposition~\ref{prop:crossing}. Strict local minimality holds on $I$ by \eqref{eq:LG}, on $(0,\frac34)$ by \eqref{eq:dual}, and transfers to $E_L(s)$ by Proposition~\ref{prop:ewald}(1).
\end{proof}

Corollary~\ref{cor:envelope} does not classify the other critical points of $E_L(s)$, and it does not determine the saddle between the two wells visible in Figure~\ref{fig:bain}.

\begin{corollary}[Near-minimizers]\label{cor:near}
Let $s\in I$ and $\Delta=H_s(Y)-H_s(F)<10^{-10}$. Then some reduced Gram matrix of $L$, after an explicit integral change of basis, equals $Q(p)$ with either $\norm{p-p_F}_2\le\sqrt{500\Delta}$, or $\Delta\ge\frac3{5000}(s-\frac34)+\frac1{500}\norm{p-p_B}_2^2$. In particular, if $s>\frac34$ and $\Delta<\min\{10^{-10},\frac3{5000}(s-\frac34)\}$, only the first alternative occurs. The analogous statement for $0<s<\frac34$ holds for $L^*$.
\end{corollary}
\begin{proof}
A representative cannot lie in an R leaf. On D and T leaves and in the cusp, $\Delta$ is at least the minimal certified gap $1.83\times10^{-10}$ or $\frac1{2000}$, respectively. The remaining cases are the local leaves, where \eqref{eq:LG} and Proposition~\ref{prop:crossing} apply.
\end{proof}

The threshold $10^{-10}$ is a margin of the certificate. It is not an estimate of the energy barrier between the two minima, and the norm is that of the chart, not a metric on the space of lattices.

\subsection{The Coulomb point}\label{sec:coulomb}
The exponent $s=\frac12$ is a single point of Theorem~\ref{thm:main}(1). Before constructing the parameter-dependent certificate, we obtained a fixed-exponent certificate for this point independently of~\cite{MuratovNovaga2026}. It used 13,151 initial boxes for the dual lattice, exact signed fixed-point arithmetic with denominator $2^{44}$, Taylor tables for the kernels, a local Hessian certificate at BCC of radius $\frac3{10000}$, and a forest with 6,536,575 nodes. Its organization differs from that of~\cite{MuratovNovaga2026}, which uses a single compact root rectangle, binary64 interval arithmetic and 46,414 leaves. We have reproduced their published certificate with their verifier, and the reference values agree (Remark~\ref{rem:coulomb}). The present proof does not depend on any of these computations.

\section{Discussion}\label{sec:discussion}

We close with remarks on the scope of the result, on the trust boundary of the proof, and on possible extensions.

\subsection{Scope}
Theorem~\ref{thm:main} concerns Bravais lattices of fixed covolume. It does not classify the other critical points of $E_L(s)$ or the basins of attraction, and it makes no statement about periodic configurations with a basis, non-periodic configurations, or positive temperature. In the physical interpretation of Section~\ref{sec:intro}, $s$ is an interaction exponent, not a temperature. The range $s>3/2$ is not covered by our computation, and Corollary~\ref{cor:all} depends on~\cite{LuoWei2026}.

\subsection{Trust boundary}
The proof consists of the written arguments of Sections~\ref{sec:lattices}--\ref{sec:proof} and the finite verification of Section~\ref{sec:exterior}. The latter relies on Python's exact integer and rational arithmetic, the Arb/FLINT library~\cite{Johansson2017} for outward-rounded ball arithmetic and incomplete Gamma functions, and SymPy for symbolic derivatives of the explicit quadratic forms. It has not been formalized in a proof assistant. In connection with our earlier fixed-exponent certificate (Section~\ref{sec:coulomb}), some auxiliary components were checked in Lean~4: the positivity and summability of the Ewald kernels, interval arithmetic primitives, and the soundness of a tree-coverage checker. These checks do not cover the certificate of Section~\ref{sec:exterior}, and the main theorem is not a Lean theorem.

\subsection{Outlook}
The method applies to other one-parameter families of lattice energies, provided an exact duality or a monotone comparison removes the degeneracies at the ends of the parameter range. In dimension four, the lattice $D_4$ is isodual, and~\cite{LuoWei4D2026} announces that it minimizes the theta function at every scale; inserting this into the four-dimensional analogue of \eqref{eq:ewald} gives the critical strip $0<s<2$ without further computation. In dimensions five to seven the candidate minimizers are less clear, and the shape space has dimension $14$, $20$ and $27$, so a direct extension of the present computation would be a substantial undertaking. Screened (Yukawa) interactions, for which the Coulomb case is the zero-screening limit~\cite{LuoWeiYukawa2026}, are a natural further test case.

\appendix
\section{Reproducibility}\label{app:repro}

The certificate package contains the 13,151 initial boxes (SHA-256 \texttt{70722251\ldots d866}), the selected forest, the frozen sources of the search, replay and audit programs, and the output of the final replay (SHA-256 \texttt{398d922e\ldots 3793}, after replacing local file paths by a placeholder). It requires Python~3 with \texttt{python-flint} (Arb/FLINT) and SymPy; the exact versions are recorded in the package. A full replay is started with a single command. It recomputes every dependency and every leaf from the initial boxes, and it requires no access to the files of the original search. Intermediate success flags produced by the search are never used as inputs. The programs, without the large evidence files, are available as a source repository~\cite{GitHubCode}. The read-only audit program re-checks the replay output in a few seconds. The main parameters of the certificate are collected in Table~\ref{tab:params}.

\begin{table}[ht]
\centering\small
\caption{Parameters of the final certificate.}\label{tab:params}
\begin{tabular}{@{}l r@{}}
\toprule
item & value\\
\midrule
initial boxes & 13,151\\
tree nodes / split nodes / leaves & 139,919 / 63,384 / 76,535\\
precision (leaves / local certificates) & 128 / 160 bits\\
parameter subintervals, crossing certificate & 75\\
parameter subintervals, local certificate (per lattice) & 150\\
truncation, local certificate & $N=6$\\
smallest certified exterior gap & $1.83\times10^{-10}$\\
wall time of the final replay (8 processes) & 1,334 s\\
\bottomrule
\end{tabular}
\end{table}

\section{Geometry of the certificate}\label{app:geometry}

\begin{figure}[tbp]
\centering
\includegraphics[width=0.82\textwidth]{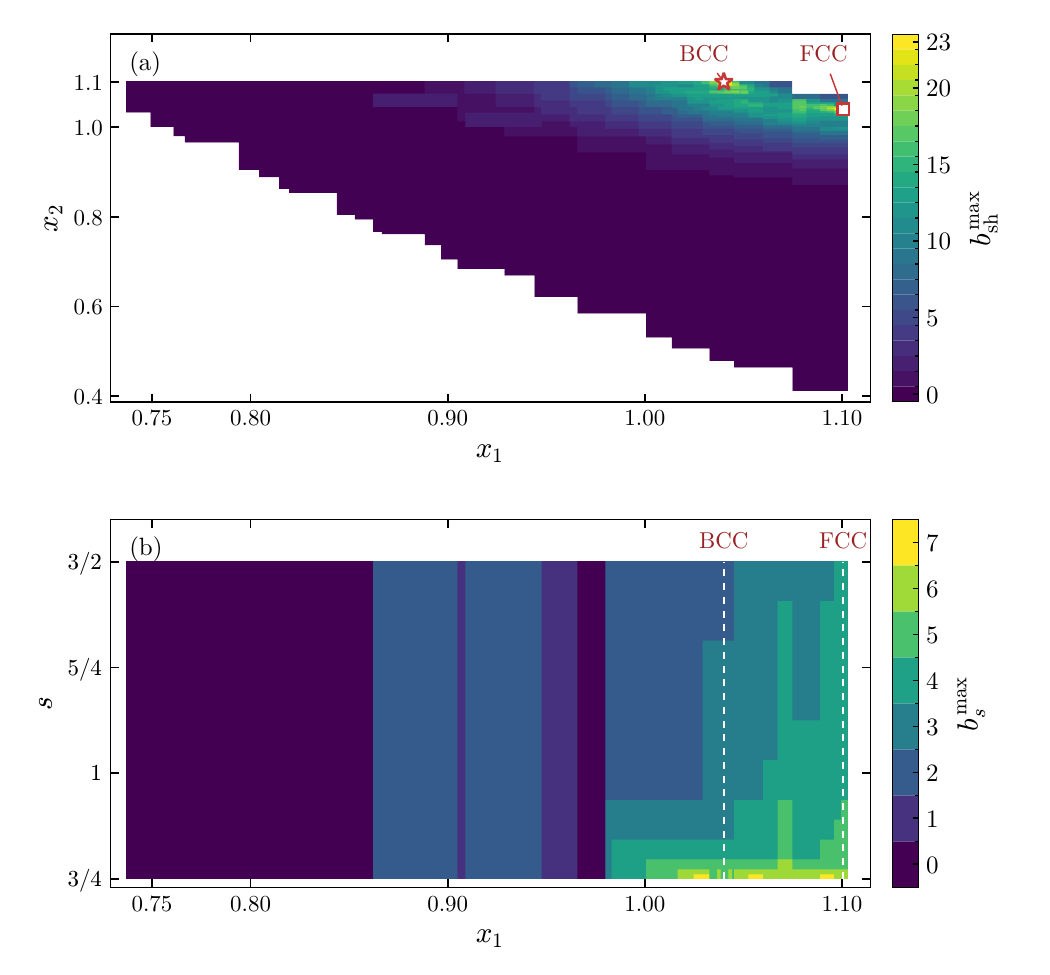}
\caption{Geometry of the final certificate, reconstructed from all 76,535 leaf boxes. (a) Projection onto $(x_1,x_2)$, with colour equal to the largest $b_{\rm sh}$ among leaf boxes whose projections cover the displayed point; the other three shape coordinates and $s$ are suppressed. The markers are the projected FCC and BCC centres. (b) Projection onto $(x_1,s)$, with colour equal to the largest $b_s$; four shape coordinates are suppressed. The dashed lines mark the centres' $x_1$ coordinates only. Overlapping projected rectangles are combined by taking the maximum, and white regions are outside their union. The coordinates are $x_1=(d_1/d_2)^{1/3}$ and $x_2=(d_2/d_3)^{1/3}$. All leaf labels, including reduced-domain exclusions, are included; this is a projection of a certificate, not an energy landscape.}\label{fig:certgeometry}
\end{figure}

This appendix describes where the subdivision of Section~\ref{sec:exterior} is concentrated. Figure~\ref{fig:certgeometry} locates it in the stored shape coordinates and the exponent. For a leaf $\cB$ at tree depth $d(\cB)$, define the numbers of parameter and shape bisections along its ancestry by
\[
b_s(\cB)=\log_2\frac{3/4}{s_+-s_-},\qquad
b_{\rm sh}(\cB)=d(\cB)-b_s(\cB).
\]
These are nonnegative integers, since each initial parameter interval is $[3/4,3/2]$ and every split is a midpoint bisection. The maximum shape count, $b_{\rm sh}=23$, occurs on 392 leaves, all in the two roots containing the cubic centres. The finest parameter subdivision, $b_s=7$, occurs on six leaves, all within $s\in[3/4,195/256]$; their parameter width is $3/512$. Thus the final certificate resolves the exponent more finely near coexistence. This is not visible in the number of leaves intersecting a fixed parameter section, which varies only from $46{,}955$ to $46{,}958$ away from split boundaries. These statistics describe the final certificate, not the running time of the search.

\section{Elementary estimates}\label{app:elem}

This appendix contains the shell-counting estimate that underlies all the infinite-tail bounds in the paper.

\begin{proof}[Proof of Lemma~\ref{lem:tail}]
The shell $\{m:\norm m_\infty=k\}$ has $(2k+1)^3-(2k-1)^3=24k^2+2$ elements. On it $A[m]\ge\alpha k^2$, so its contribution is at most $\phi(k)=(24k^2+2)f(\alpha k^2)$. By hypothesis, $\phi(k)e^{\beta k^2}$ is nonincreasing for $k\ge K$, and $k^2\ge K^2+(2K+1)(k-K)$ for integers $k\ge K$. Hence $\phi(k)\le\phi(K)e^{-\beta(2K+1)(k-K)}$, and summing the geometric series gives the claim.
\end{proof}

For $f(x)=G(a,\pi x)$ with $a\le2$ and $\beta=\pi\alpha$, Lemma~\ref{lem:G}(4) gives $(24k^2+2)f(\alpha k^2)e^{\beta k^2}\le(24k^2+2)\bigl[(\pi\alpha k^2)^{-1}+(\pi\alpha k^2)^{-2}\bigr]$, which is decreasing in $k$, so the lemma applies with $f(\alpha k^2)$ replaced by this explicit majorant; the same holds for $J(a,\pi x)\le G(3,\pi x)$ when $0\le a\le\frac32$, and for the derivative kernels in Section~\ref{sec:local}.

\section*{Statements and Declarations}

\noindent\textbf{Competing interests.} The authors declare no competing interests.

\noindent\textbf{Data availability.} The source code of the search, replay and audit programs, the initial boxes and the dependency certificates are available on GitHub~\cite{GitHubCode}. The complete evidence files (the selected forest and the output of the final replay, about 350 MB) are available from the authors on request.

\noindent\textbf{Use of AI tools.} Large-language-model-based coding agents were used extensively in this work: to write and audit the programs of Section~\ref{sec:exterior}, to draft the analytic arguments, and to prepare this manuscript. The authors have checked the mathematical arguments and take full responsibility for the content.


\bibliographystyle{unsrt}
\bibliography{references}

\end{document}